\documentclass[conference]{IEEEtran}
\IEEEoverridecommandlockouts
\usepackage{amsmath,amsfonts}
\usepackage{algorithmic}
\usepackage{algorithm}

\usepackage{array}
\usepackage{breqn}
\usepackage[caption=false,font=normalsize,labelfont=sf,textfont=sf]{subfig}
\usepackage{textcomp}
\usepackage{cite}
\usepackage{upgreek}
\usepackage{svg}

\usepackage{hyperref}
\hypersetup{
    colorlinks = true,
    allcolors = blue
}

\usepackage{multirow}
\usepackage{stfloats}
\renewcommand{\arraystretch}{1.5} 
\usepackage{url}
\usepackage{pgfplots}
\usepackage{verbatim}
\usepackage{pgfplotstable}
\usepackage{graphicx}
\usepackage{tikz}
\usepackage{color,soul} 
\usepackage{xcolor}
\def\BibTeX{{\rm B\kern-.05em{\sc i\kern-.025em b}\kern-.08em
    T\kern-.1667em\lower.7ex\hbox{E}\kern-.125emX}}

\begin{document}

\title{An Area-Time-Efficient Pipelined Design for Binary Neural Networks}\vspace{-0.2cm}

\author{\IEEEauthorblockN{Joseph Yousry Attalla, Patriot Benton, Tomas Aparicio, and Tuy Tan Nguyen*}
\IEEEauthorblockA{\textit{Department of Electrical and Computer Engineering} \\\textit{FAMU-FSU College of Engineering, Florida State University}\\
Tallahassee, FL 32310, USA \\
\{jya22, pb23r, ta22e, tuy.nguyen\}@fsu.edu}

\thanks{This work was supported by the Department of Electrical and Computer Engineering, FAMU-FSU College of Engineering and Undergraduate Research Opportunity Program, Florida State University.}
}

\maketitle
   
\begin{abstract}

Binary neural networks (BNNs) offer a lightweight alternative to high-precision architectures by compromising absolute accuracy for significant improvements in hardware footprint and execution time. This efficiency is achieved by replacing floating-point precision with 1-bit quantization across all levels of computation. In this paper, we present an efficient BNN design that demonstrates significant improvements in resource utilization and power efficiency compared with comparable hardware implementations reported over the past decade. The results highlight the continued scalability and practicality of BNNs, demonstrating that carefully optimized single-bit architectures can narrow the accuracy gap while delivering substantial hardware benefits. This contribution reinforces the potential of BNNs as a viable solution for future resource-constrained System-on-Chip (SoC) platforms, including applications where computational efficiency and model accuracy must be jointly optimized.

%The findings serve as a strong indication of the continued potential to enhance BNN accuracy, demonstrating that single-bit networks can eventually serve as a viable replacement even in applications that traditionally prioritize precision at all costs within System on chip (SoC) architectures.
\end{abstract}

\begin{IEEEkeywords}
Binary neural network, MNIST, FPGA, SoC
\end{IEEEkeywords}

\section{Introduction}
Deep neural networks (DNNs) excel at image processing but remain highly resource-intensive, requiring extensive floating-point memory and millions of multiply-accumulate operations. To enhance computational speed, minimize silicon area, and reduce power consumption, binary neural networks (BNNs) offer a hardware-minimizing solution by quantizing weights and activations to a single bit. This drastically reduces memory overhead and accelerates execution.

This paper presents a BNN architecture trained on the Modified National Institute of Standards and Technology (MNIST) handwritten digit dataset \cite{lecun1998mnist}. The proposed design maintains comparable classification accuracy while maintaining or exceeding their characteristic hardware efficiency. The remainder of this paper is organized as follows: Section II explains BNN mathematical foundations; Section III outlines the network architecture and hardware specifications; Section IV presents experimental results; and Section V concludes the paper. The implementation is publicly available online\footnote{\url{https://github.com/josephattalla/hardware-binary-neural-network}}.

\section{Binary Neural Networks}
% discuss main function of neural networks, necessity for BNN on FPGAs
Fundamentally, DNNs perform numerous MAC operations on 32-bit single-precision floating-point values. A fully-connected DNN with layer sizes $n_0, n_1, n_2, ..., n_L$ requires $\sum_{i=1}^{L}{n_{i-1}n_{i}}$ total weights and an equal number of MAC operations for a single inference. For a network with a $784\text{-}256\text{-}10$ topology, this yields $784 \times 256 + 256 \times 10 = 200,704 + 2,560 = 203,264$ weights and MAC operations, requiring approximately $813$ KB of memory for weights alone. As models increase in size and complexity to promote generalizing learning, the number of weights and MAC operations scales rapidly.

% discuss the fix, BNNs
BNNs \cite{hubara2016binarized} address this by constraining weights and activations to $\{-1, +1\}$ via the deterministic sign function~\cite{courbariaux2015binaryconnect}, $x^b = \mathrm{Sign}(x) = +1$ if $x \ge 0$, and $-1$ otherwise. A latent full-precision copy of each weight is maintained and updated via gradient descent. Between binarized layers, Hardtanh clips activations to $[-1,+1]$, bounding the pre-binarization range and improving gradient behavior relative to an unbounded activation.

% inference
With the proposed BNN method, weights can be mapped to single-bit values via $w_b=(w+1)/2$. This same encoding reduces each MAC to a 1-bit XNOR, with accumulation performed via popcount and the true sum recovered by a single subtraction, $w \cdot x = 2 \cdot \text{popcount}(w_b \overline{\oplus} x_b) - n$.

\section{Design and Implementation}

%In this section, we describe the network architecture, training configuration, and hardware realization of the proposed BNN, evaluated on the MNIST dataset \cite{lecun1998mnist}. Prior to training, input images are preprocessed from grayscale to binary by thresholding pixel intensities: each pixel $x \in [0,1]$ is mapped to $1$ if $x > 0.5$, and $0$ otherwise. 

\subsection{Network Architecture}
The binarized layer primitives and training infrastructure are adapted from the open-source PyTorch \cite{paszke2019pytorch} BNN implementation of Mocerino \cite{mocerino_bnn_pytorch}, which provides \texttt{Binarize} and \texttt{BNNLinear} modules implementing the latent-weight binarization scheme in \cite{courbariaux2015binaryconnect}. Using these primitives, we define a two-layer fully-connected network with a $784\text{-}256\text{-}10$ topology, matched to the $28\times28$ MNIST input dimensionality and 10-class output. Both layers are implemented as \texttt{BNNLinear} modules without bias terms, binarizing weights and activations as described in Section II. A Hardtanh nonlinearity is applied to the hidden layer output prior to binarization by the second layer. Batch normalization is omitted to maintain a fully-binary datapath suitable for hardware deployment.

The network is trained for 300 epochs using stochastic gradient descent with a learning rate of $0.001$, decayed by a factor of $0.1$ at epochs 80 and 150, with a batch size of 128.

%\begin{figure}[!t]
%\centering
%\includegraphics[width=0.48\textwidth]{design.png}
%\caption{Figure title.}
%\label{fig:unified}
%\end{figure}

\subsection{Hardware Implementation}

\begin{figure}[!t]
\centering
\includegraphics[width=\linewidth]{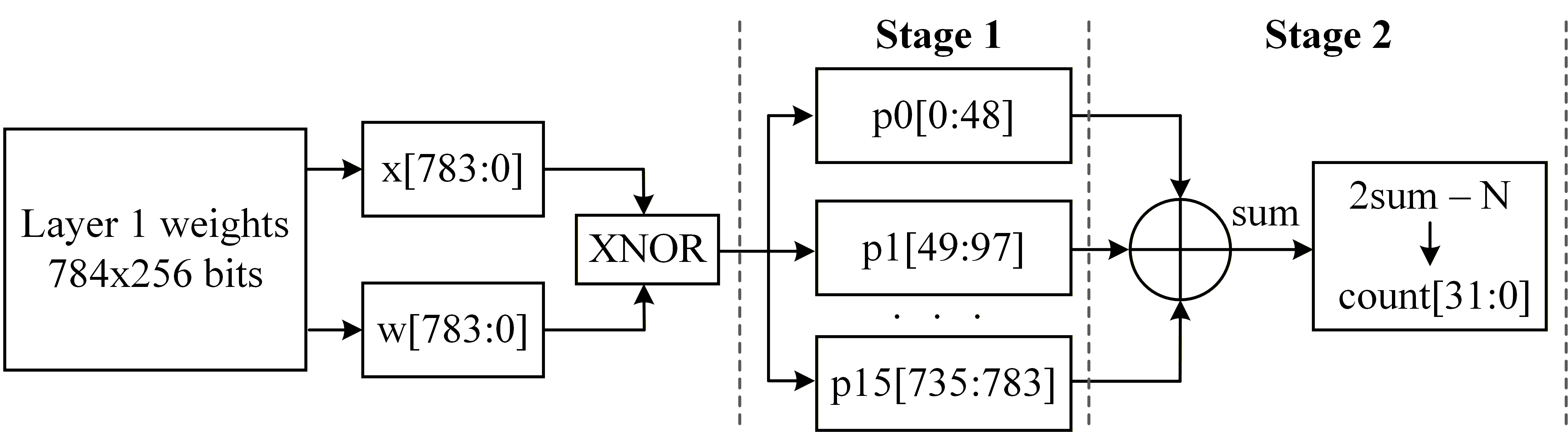}
\caption{Architecture of the two-stage pipelined neuron module. Binary weights are preloaded from on-chip BRAM each inference cycle. Stage 1 computes 16 independent 49-bit partial popcounts (p0--p15) in parallel; Stage 2 accumulates the partial results and applies the BNN activation function $2 \times \text{popcount} - N$ to produce a signed output score.}
\label{fig:unified}
\end{figure}

The key architectural contribution is a two-stage pipelined neuron that performs time-multiplexing, illustrated in Fig.~\ref{fig:unified}. One \texttt{neuron\_pipelined} instance is reused across 256 computations in the first layer over successive clock cycles rather than using 256 parallel copies. Rather than using a straightforward 784-bit sequential popcount, 16 independent partial popcounts of 49 bits each are implemented in Stage 1. The results are then summed and the BNN activation $(2 \times \text{popcount}) - N$ is applied in Stage 2, breaking a 26~ns critical path.

Each stage is gated by a clock enable, reducing dynamic power by suppressing switching outside active computation. Layer-one binary weights are stored in BRAM, freeing LUTs for functional logic. The argmax is restructured as a four-level tournament tree, boosting $f_{\max}$ over a nine-comparator chain.

\section{Experimental Results}
The proposed two-stage pipelined BNN architecture was evaluated on Xilinx Zynq UltraScale+ FPGA platform. A comprehensive comparison of the implementation results between this work and its predecessors is presented in Table~\ref{tab:comparison}. As can be seen, the proposed design requires only 4,234 LUTs and 11 BRAMs, which is significantly fewer than the resources required by \cite{ertorer2025bnn} and \cite{umuroglu2017finn}. Additionally, the proposed design operates at a frequency of 182 MHz, achieves a comparable classification accuracy of 90.37\%, and consumes less power than the architectures presented in \cite{ertorer2025bnn} and \cite{umuroglu2017finn}.

To ensure a fair comparison between designs across different FPGA platforms, we utilize the area$\times$time as a key metric. The area is calculated based on equivalent slices \cite{hien-tcasii-2026}. As the design in \cite{umuroglu2017finn} did not report the FFs, our area evaluation specifically focuses on LUTs and BRAMs. As shown in Table~\ref{tab:comparison}, our design achieves an optimal area-time product of 1626, which represents a mere 45.6\% and 1.8\% of the values reported in \cite{ertorer2025bnn} and \cite{umuroglu2017finn}, respectively. This highlights the superior efficiency of the proposed design in achieving an optimal area-time balance.

\begin{table*}[!t]
\centering
\small
\caption{Comparison with Prior BNN Implementations on MNIST}
\label{tab:comparison}
\renewcommand{\arraystretch}{1.1}
\setlength{\tabcolsep}{0.28em}
\begin{tabular}{cccccccccccc}
\hline
\textbf{Work} & \textbf{Device} & \textbf{LUTs} & \textbf{FFs} & \textbf{BRAMs} & \textbf{Acc.} & \textbf{Fmax} & \textbf{Latency} & \textbf{Img/s} & \textbf{Power} & \textbf{EqS}$^\dagger$ & \textbf{Area $\times$ Time}$^\ddagger$ \\
\hline
\cite{ertorer2025bnn} &
Artix-7 &
16,497$^\P$ &
15,888$^\P$ &
132$^\P$ &
84.00\% &
80~MHz &
17.8~$\upmu$s &
56,179 &
0.617~W &
5,471 &
97,384 \\

SFC-max~\cite{umuroglu2017finn} &
ZC706 &
91,131 &
-- &
4.5 &
95.83\% &
200~MHz &
0.31~$\upmu$s &
12,361,000 &
7.3~W &
11,507 &
3,567 \\

%\cite{liang2018fpbnn} & Stratix-V &364,602$^\S$ &-- &2,210 &98.24\% &150~MHz &3.39~$\upmu$s &295,015 &26.2~W &102,653$^\S$ &347,994 \\

%\textbf{Ours} & \textbf{Artix-7} & \textbf{4,103} & \textbf{2,195} & \textbf{11} & \textbf{90.37\%} & \textbf{81~MHz} & \textbf{4.5~$\upmu$s} &\textbf{224,377} & \textbf{0.144~W} &\textbf{797} & \textbf{3,587} \\

\textbf{Ours} &
\textbf{UltraScale+} &
\textbf{4,234} &
\textbf{2,195} &
\textbf{11} &
\textbf{90.37\%} &
\textbf{182~MHz} &
\textbf{2.0~$\upmu$s} &
\textbf{503,927} &
\textbf{0.606~W} &
\textbf{813} &
\textbf{1,626} \\
\hline

\multicolumn{6}{l}{\scriptsize $^\dagger$ EqS $=\left\lfloor\frac{\mathrm{LUT}}{8}\right\rfloor+\left(\frac{\mathrm{BRAM}}{4.5}\right)\times116.2$~\cite{hien-tcasii-2026}.} & \multicolumn{6}{l}{\scriptsize $^\ddagger$ Area $\times$ Time $=$ EqS $\times$ latency ($\upmu$s), reported in EqS$\cdot\upmu$s.} \\

\multicolumn{6}{l}{\scriptsize $^\P$ Derived from reported peak utilization percentages on XC7A100T.}& \\%\multicolumn{6}{l}{\scriptsize $^\S$ Stratix-V ALMs converted to LUT-equivalent via ALM $\times$ 2.} &
\end{tabular}
\end{table*}

\section{Conclusion}
This paper presents a pipelined BNN architecture that achieves a significantly reduced hardware complexity and lower power consumption while sustaining competitive accuracy compared to state-of-the-art MNIST implementations. Notably, the proposed design delivers the lowest area-time product and consumes less power than existing solutions. These results demonstrate that continued optimization of BNN hardware is highly viable, bringing single-bit architectures closer to achieving the performance parity required to replace high-precision floating-point implementations in resource-constrained or time-sensitive applications. Future work includes matching the accuracy and latency through deployment on higher-end devices and optimized network architectures.

\bibliographystyle{IEEEtran}
\bibliography{refs}

\end{document}